\documentclass[11pt]{article}
\usepackage[utf8]{inputenc}
\usepackage[T1]{fontenc}
\usepackage{lmodern}
\usepackage[margin=1in]{geometry}
\usepackage{amsmath,amssymb,array}
\usepackage{booktabs}
\usepackage{graphicx}
\usepackage[round]{natbib}
\usepackage[hyphens]{url}
\usepackage[colorlinks=true,linkcolor=blue,citecolor=blue,urlcolor=blue]{hyperref}

\newcommand{\pkg}[1]{\textbf{#1}}
\newcommand{\CRANpkg}[1]{\href{https://CRAN.R-project.org/package=#1}{\pkg{#1}}}

\title{RChiSquare: A Unified Framework for Chi-Square Tests in One, Two and Three Dimensions}
\author{Wolfgang Rolke\\
Department of Mathematical Sciences, University of Puerto Rico -- Mayag\"uez\\
}
\date{}

\begin{document}
\maketitle

\begin{abstract}
Chi-square tests remain widely used despite the availability of more powerful
goodness-of-fit and two-sample procedures. Their appeal lies in their broad
applicability to discrete and continuous data, in one or more dimensions, and
in a well-developed large-sample theory that facilitates significance testing,
power estimation, and sample-size planning. Although their power depends on
the choice of partition, relatively few well-chosen cells can provide useful
performance. The RChiSquare package provides a unified interface to the
Cressie--Read family of power-divergence statistics for discrete and continuous
observations in one, two and three dimensions. It accommodates fully specified
and composite goodness-of-fit hypotheses, two-sample testing, parameter
estimation, analytic and simulation-based power calculations, and sample-size
determination. The examples illustrate testing, analytic power calculations, and sample-size planning, including comparisons
with alternative procedures. They demonstrate the use of the routines rather than providing a simulation-based calibration study. The emphasis is on making established methods available within one coherent workflow.
\end{abstract}

\section{Introduction}\label{sec:introduction}

In a goodness-of-fit problem we have observations $X_1,\ldots,X_n$ from an
unknown distribution $F$ and wish to test whether $F$ belongs to a specified
family $F_\theta$. The parameter $\theta$ is usually unknown and must be
estimated from the observations. In a two-sample problem, independent samples
$X_1,\ldots,X_n$ and $Y_1,\ldots,Y_m$ are used to test whether their underlying
distributions are equal. Both problems occur throughout the applied sciences,
and chi-square tests remain useful because they can be applied to discrete
observations and to continuous observations after partitioning their sample
space.

A large number of \textbf{R} packages implement chi-square tests \citep{Rsoftware}. This is a
strength of the \textbf{R} ecosystem, but it can also make a complete analysis
unnecessarily difficult. A user must first identify which implementation
supports the data type, dimension, null hypothesis, and method of parameter
estimation. Different packages may require raw observations, cell counts,
probability vectors, or a particular effect-size measure. Power and sample-size
calculations may require additional software. These differences can be
particularly burdensome for scientists whose primary expertise is not
statistical computing.

For example, the \CRANpkg{pwr} package \citep{pkg_pwr} offers an analytic chi-square power
calculation using Cohen's effect size $w$. In a multinomial goodness-of-fit
problem, this quantity is computed from null and alternative cell probabilities
as $w^2=\sum_j(p_{1j}-p_{0j})^2/p_{0j}$. This is a perfectly useful interface
for users who already have the appropriate probability vectors. It is less
direct when the scientific question is expressed in terms of probability
distributions, when the data are continuous, or when null parameters must be
estimated. The objective of \CRANpkg{RChiSquare} is to allow users to work more
directly with such statistical specifications.

\pkg{RChiSquare} is distributed under the GPL-3 license and is available on CRAN \citep{pkg_RChiSquare}. The accompanying R Markdown document provides reproducible examples; the reported calculations were generated using version 1.0.0.

The principal contribution of \pkg{RChiSquare} is computational and practical:
it unifies established procedures rather than proposing a new chi-square
statistic. It supports the Cressie--Read power-divergence family for both
goodness-of-fit and two-sample problems, discrete and continuous data, and
one-, two-, and three-dimensional observations. It also provides tools for estimating rejection probabilities and power,
and determining sample sizes under user-specified conditions. A Shiny interface \citep{pkg_shiny} is available
for one-dimensional tests.

\section{Why chi-square tests?}\label{sec:whychi}

Chi-square tests go back to \citet{pearson1900}. For many alternatives other
goodness-of-fit and two-sample tests, for example those based on the empirical
distribution function, have considerably higher power, and the examples below
include such comparisons. This package does not advocate a chi-square test in
preference to a more powerful procedure. Chi-square tests nevertheless have
four properties that explain their continued use and motivate this package.

\emph{Generality.} The same principle, comparing observed and expected counts
in the cells of a partition, applies to discrete and continuous data, to
goodness-of-fit and two-sample problems, and to one or several dimensions.
Continuous data need a partition, and the number of cells grows quickly with
the dimension, so this generality does not remove the need for judgment.

\emph{Analytic power.} Chi-square statistics have a well-developed
large-sample theory \citep{fisher1925,cressieread1984}, giving approximate
$p$-values and, for specified alternatives, noncentral chi-square
approximations to power and sample size. This matters most for large samples:
with $n$ in the hundreds of thousands or millions, simulation-based power and
sample-size calculations, which repeat the complete test many times, become
prohibitive. Analytic approximations exist for some other tests, but with
restrictions. Likelihood ratio tests against a specified parametric
alternative are directed at that alternative rather than omnibus. Neyman
smooth tests \citep{neyman1937,raynerbest1989} have a noncentral chi-square
approximation only for a fixed orthonormal system and a fixed number of
components $k$; such a test has no power against departures orthogonal to
these components, and the data-driven versions that select $k$
\citep{ledwina1994,kallenbergledwina1997} are omnibus but lose the simple
approximation. For tests based on the empirical distribution function, and
especially for their multivariate and two-sample versions, no practical
analytic approximation is available, and for composite null hypotheses even
the null distribution usually requires a parametric bootstrap. For the
chi-square test the number of cells is chosen in advance as a function of $n$,
so the test remains consistent as the number of cells grows with $n$, while its
power keeps the noncentral chi-square approximation. Among omnibus
goodness-of-fit and two-sample tests it is therefore the one for which an
analytic power approximation is standard and applies across data types,
dimensions and composite null hypotheses. To our knowledge, \pkg{RChiSquare}
is the first software to provide analytic power and sample-size calculations
for chi-square tests in this generality, without repeated simulation of the
test.

\emph{Useful power with few cells.} Power depends on how well the partition
captures the departure from the null. More cells do not necessarily help:
finer partitions create sparse cells and more degrees of freedom without a
compensating gain in sensitivity, and coarse, well-chosen partitions can be
effective, as the fitted-normal example below shows.

\emph{Interpretability.} The statistic is a sum of cell contributions, which
show where a model fails to fit.

Chi-square tests are familiar to many applied scientists and will continue to
be used. \pkg{RChiSquare} aims to make them easier to carry out, and
especially to make the power and sample-size calculations accessible, which
otherwise require specialized statistical programming.

\section{Existing software and motivation}\label{sec:software}

Several packages provide overlapping, but not identical, functionality.
The base \texttt{stats::chisq.test} function \citep{Rsoftware} handles categorical
goodness-of-fit and contingency tables. \CRANpkg{EnvStats} \citep{pkg_EnvStats}, \CRANpkg{vcd} \citep{pkg_vcd}, and
\CRANpkg{fitdistrplus} \citep{pkg_fitdistrplus} offer forms of goodness-of-fit testing for fitted
univariate distributions. \CRANpkg{nortest} \citep{pkg_nortest} provides a Pearson chi-square test specifically for normality, using equal-probability classes. \CRANpkg{discretefit} \citep{pkg_discretefit} provides Monte Carlo goodness-of-fit tests for discrete distributions, including Pearson and likelihood-ratio statistics. The \CRANpkg{verification} package \citep{pkg_verification} implements power-divergence
statistics for categorical counts. The \pkg{pwr} package \citep{pkg_pwr} provides analytic
power and sample-size calculations for chi-square tests given an effect size
and degrees of freedom. Specialized procedures are available elsewhere,
including spatial quadrat tests in \CRANpkg{spatstat.explore} \citep{pkg_spatstat_explore}.

Other R packages with more specialized or tangentially related functionality include \CRANpkg{chisquare} \citep{pkg_chisquare} for contingency-table independence tests, \CRANpkg{pwrss} \citep{pkg_pwrss} and \CRANpkg{WebPower} \citep{pkg_WebPower} for chi-square power and sample-size calculations, \CRANpkg{XNomial} \citep{pkg_XNomial}, \CRANpkg{EMT} \citep{pkg_EMT}, and \CRANpkg{ExactMultinom} \citep{pkg_ExactMultinom} for exact multinomial goodness-of-fit testing, and \CRANpkg{coin} \citep{pkg_coin} and \CRANpkg{infer} \citep{pkg_infer} for permutation- or simulation-based inference.

Table~\ref{tab:software} summarizes selected capabilities relevant to the
present paper. It is a comparison of the principal documented workflows,
not an exhaustive census of CRAN, and ``counts'' should not be interpreted as
native handling of multidimensional observations. Any multidimensional
partition can in principle be flattened into a categorical table, but doing
so leaves the user responsible for constructing cells and their probabilities.

\begin{table}[!htbp]
\centering
\caption{Selected existing approaches to chi-square analysis. ``Fitted GOF''
indicates support for at least some composite-null goodness-of-fit problems;
the entries do not imply that every distribution or estimation method is
supported.}
\label{tab:software}
\small
\begin{tabular}{p{0.24\linewidth}p{0.23\linewidth}p{0.21\linewidth}p{0.21\linewidth}}
\toprule
Software & Principal input/problem & Fitted GOF & Power analysis\\
\midrule
\texttt{stats::chisq.test} & Category counts; contingency tables & No automatic fitting & Separate workflow\\
\pkg{EnvStats} & Univariate GOF & Selected models & Separate workflow\\
\texttt{vcd::goodfit} & Univariate count GOF & Selected count models & Separate workflow\\
\pkg{fitdistrplus} & Fitted univariate GOF summaries & Yes, via fitted model & Separate workflow\\
\texttt{nortest::pearson.test} & Continuous univariate normality only & Normal mean and variance estimated & Not provided\\
\pkg{discretefit} & Discrete GOF from counts and null probabilities & No automatic fitting & Not provided\\
\pkg{verification} & Categorical power divergences & Not a general fitted-GOF interface & Separate workflow\\
\texttt{pwr::pwr.chisq.test} & Effect size and degrees of freedom & Not a testing function & Analytic\\
\pkg{RChiSquare} & Raw or aggregated data; GOF and two-sample; 1D--3D & Yes & Analytic and simulation\\
\bottomrule
\end{tabular}
\end{table}

The practical advantage of an integrated implementation is not simply fewer
function names. It is that the same statistical specification can be carried
from hypothesis testing to an assessment of power and then to sample-size
planning, while retaining consistent conventions for partitions, divergence
statistics, and reported results. Users still need to understand the
assumptions of the tests and the consequences of choosing particular bins;
software integration cannot replace statistical judgment.

\section{Statistical framework}\label{sec:methods}

\subsection{Power-divergence statistics}

Let $O_j$ and $E_j$ be the observed and expected counts in $K$ cells.
The Cressie--Read statistic is
\begin{equation}
 T_\lambda =
 \frac{2}{\lambda(\lambda+1)}
 \sum_{j=1}^{K} O_j
 \left[\left(\frac{O_j}{E_j}\right)^\lambda-1\right],
 \label{eq:cr}
\end{equation}
with continuous limits at $\lambda=0$ and $\lambda=-1$.
The choice $\lambda=1$ gives Pearson's statistic
$\sum_j(O_j-E_j)^2/E_j$, and $\lambda=0$ gives the
likelihood-ratio statistic $2\sum_j O_j\log(O_j/E_j)$ \citep{wilks1938}.
Other values include the Freeman--Tukey and
Cressie--Read recommendations \citep{cressieread1984}.
The appropriate conventions for empty cells and limiting expressions are
handled by the implementation.

In a fully specified goodness-of-fit problem, the expected count is
$E_j=np_{0j}$. With $r$ fitted parameters, the usual asymptotic
reference distribution for a suitable minimum-divergence procedure has
$K-1-r$ degrees of freedom, subject to regularity conditions \citep{fisher1922,fisher1924,moore_spruill_1975}.

For a two-sample test, let \(O_{1j}\) and \(O_{2j}\) denote the observed counts in cell \(j\) from samples of sizes \(n\) and \(m\), respectively. Under the null hypothesis that both samples have the same distribution, the expected counts are \(E_{1j}=n(O_{1j}+O_{2j})/(n+m)\) and \(E_{2j}=m(O_{1j}+O_{2j})/(n+m)\). The power-divergence statistic is then applied to the resulting \(2\times K\) contingency table, with \(K-1\) degrees of freedom under the usual asymptotic conditions. No parametric distribution needs to be specified or fitted.
\subsection{Continuous observations and fitted null models}

For continuous observations, the sample space must first be partitioned.
The package supports equal-space (ES) and equal-probability (EP)
constructions, as well as user-supplied boundaries. In two or three
dimensions, partitions are Cartesian grids. Joint cell probabilities
are obtained from the specified joint cumulative distribution function,
using the inclusion--exclusion formula at the cell corners.
The default minimum expected count is controlled by
\texttt{minexpcount} (normally 5). In one-dimensional continuous
goodness-of-fit tests, neighboring bins are combined when their
expected counts are too small. In multidimensional goodness-of-fit
tests, the routine repeatedly selects the region with the smallest
expected count below this threshold and combines it with the
face-adjacent region having the smallest expected count. Adjacency is
updated after each merge, so the resulting regions need not be
rectangular. Null probabilities for the elementary Cartesian cells
are calculated by inclusion--exclusion from the joint CDF and summed
within each merged region; observed counts are summed in the same way.
For two-sample tests, merging uses observed counts rather than
fitted-null expected counts: for continuous data, regions are merged
until the smaller sample's expected count,
$\min(n,m)(O_{1j}+O_{2j})/(n+m)$, reaches the threshold; for discrete
data, until the pooled count $O_{1j}+O_{2j}$ does. Merging stops
when the threshold is satisfied or no further merge is possible.
With $K$ retained regions the Pearson two-sample and fully specified
GOF tests use $K-1$ degrees of freedom; a regular composite-null
minimum-divergence GOF test with $r$ fitted parameters uses $K-1-r$.
Such merging can change the number of final cells and hence the
reported degrees of freedom. The returned
cell counts and degrees of freedom should therefore be checked for
the specific analysis; merging does not itself guarantee nominal
finite-sample Type~I error.

Under a composite goodness-of-fit null, the user supplies either a single parameter vector or a function
estimating the parameters from the observations. For continuous GOF,
preliminary estimates determine the expected counts used to construct
and merge cells. Once the partition is fixed, these estimates serve as
starting values for minimum-divergence fitting on that partition. The resulting minimum-divergence estimates,
not the preliminary raw-data estimates, are used in the final test
statistic. The fitted parameters, final cells,
test statistic, degrees of freedom, and $p$-value are available in the
returned result. Consequently, a composite-null analysis should not be
treated as if the distribution were fully specified. Data-dependent
cell boundaries and estimated parameters have an established
asymptotic literature, including the general treatment of random
cells and composite hypotheses by \citet{moore_spruill_1975}.
The applicability of a particular chi-square reference distribution
depends on the estimation and partitioning procedure; the familiar
$K-1-r$ rule is not an unconditional finite-sample guarantee.

\pkg{RChiSquare} does not guarantee nominal Type~I error for every
combination of null model, sample size, partition and statistic.
Instead, its simulation tools allow users to estimate the null
rejection probability for their chosen configuration, repeating the
complete procedure, including estimation and cell construction.
This is an empirical calibration check, not a proof of exact size;
its precision depends on the number of Monte Carlo replications.
For an individual data set the asymptotic $p$-value can also be replaced
directly: \texttt{p\_method="bootstrap"} gives a parametric bootstrap
$p$-value for goodness-of-fit tests, drawing samples of the observed size
from the fitted null and repeating the complete procedure on each, and
\texttt{p\_method="permutation"} gives a permutation $p$-value for
two-sample tests. Neither relies on the chi-square approximation or its
degrees of freedom.

\subsection{Power and sample size}

For specified null and alternative distributions, the package offers
simulation-based power estimation by repeatedly generating data and
carrying out the complete test. For supported Pearson procedures,
analytic approximations are also available. The analytic calculations
apply established large-sample chi-square theory rather than a new
power formula proposed in this paper \citep{fisher1925,cressieread1984}.

To recall the classical calculation, consider $k$ fixed cells with
strictly positive null probabilities $p_1,\ldots,p_k$ and specified
alternative probabilities $q_1,\ldots,q_k$. For a Pearson statistic
with a fully specified null, the usual noncentral chi-square power
approximation takes the form
\[
  \Pr\{\chi^2_{k-1}(\lambda)>\chi^2_{k-1,1-\alpha}\},
  \qquad
  \lambda=n\sum_{j=1}^{k}\frac{(q_j-p_j)^2}{p_j}.
\]
Here $\chi^2_{k-1,1-\alpha}$ is the central chi-square critical
value. This familiar approximation is a large-sample calculation,
not an exact finite-sample identity; its accuracy depends on the
sampling regime and the cell probabilities. In particular, this
simple expression is not a universal formula for every testing
configuration implemented in the package.

For a two-sample Pearson test with fixed cells, let $p_j$ and $q_j$
denote the cell probabilities in samples of sizes $n$ and $m$,
respectively, and put $N=n+m$, $\rho=n/N$, and
$\bar p_j=\rho p_j+(1-\rho)q_j$. The corresponding discrepancy is
\[
  G=\rho(1-\rho)\sum_{j=1}^{k}
       \frac{(p_j-q_j)^2}{\bar p_j},
  \qquad NG=\frac{nm}{n+m}\sum_{j=1}^{k}
       \frac{(p_j-q_j)^2}{\bar p_j}.
\]
The quantity $NG$ is the usual Pearson two-sample noncentrality
expression. The package's analytic two-sample implementation does
not simply substitute it into a noncentral chi-square distribution:
it calculates the approximate mean $k-1+NG$ and a variance based on
the two multinomial samples, then reports a normal approximation
and a moment-matched scaled noncentral $\chi^2$ approximation; when no
scaled noncentral $\chi^2$ matches both moments, a scaled central
$\chi^2$ with the same mean and variance (Satterthwaite) is used.
Alternative cell probabilities are estimated from simulated reference
datasets. Their number is chosen automatically: a pilot sample gives the
largest cell variance $v=\max_j q_j(1-q_j)$, and the reference is enlarged
to $\max(10^4, 1.25\,v/0.001^2)$ observations per sample, so that each cell
probability has a standard error of about $0.001$. For one-dimensional
continuous data, a representative partition is computed from the pooled
reference data; for discrete and multidimensional data, the power is
averaged over the data-dependent partitions of successive reference
datasets until the Monte Carlo standard error of the average is below
$0.002$. These two-sample analytic values therefore carry some Monte Carlo
error. The same automatic rule is used for goodness-of-fit power when no
alternative CDF is supplied; the number of simulation replications $B$
plays no role in the analytic calculations.

For a composite goodness-of-fit null, the analytic Pearson calculation
uses a fixed reference partition and minimizes the population Pearson
discrepancy $\sum_j\{q_j-p_j(\theta)\}^2/p_j(\theta)$ over the null
parameters to obtain the population projection $\theta^*$ \citep{moore_spruill_1975}. With $r$
fitted parameters and $K$ cells it uses $K-1-r$ degrees of freedom;
the discrepancy and multinomial variance at $\theta^*$ then determine
the normal and moment-matched scaled noncentral $\chi^2$ power
approximations. This is not the naive fully specified-null noncentral
$\chi^2$ calculation. In one dimension the analytic method uses a fixed
representative partition; in two and three dimensions it averages the
approximation over the partitions obtained from reference samples of size
$n$, computing $\theta^*$ separately for each partition. When moment
matching is infeasible, a Satterthwaite scaled central $\chi^2$
approximation is used. In simulation mode, the complete test, including
parameter re-estimation where applicable, is repeated in each
replication. Thus analytic and simulated power answer related but
not identical computational questions, and simulation is useful
when the approximation is questionable for a particular example.

At present, analytic power is restricted to Pearson's statistic;
simulation-based power estimation is available for other supported
members of the Cressie--Read family. Simulated power can also be computed
for the bootstrap-calibrated goodness-of-fit test; instead of $B^2$ tests,
the null distribution of the statistic is simulated once, from the null
member closest to the alternative, and each of $B$ tests under the
alternative is compared with it, so that $2B$ tests suffice. The package also provides
sample-size searches for a target power. The search uses a sample-size
grid rounded to two significant decimal digits. It first locates an
analytic estimate on this grid, starting at the lower sample-size bound,
doubling to bracket the target and bisecting over grid indices; the
simulation stage then starts from the analytic estimate and brackets the
target outward by doubling, followed by bisection.
At sizes around 2,300, candidate values are spaced by 100; the returned
size is therefore the smallest qualifying grid point, not necessarily
the smallest qualifying integer. This search assumes power is
approximately nondecreasing in sample size, an assumption that can be
violated by simulation variability. For continuous-data tests, users
specify whether the search is for the ES or EP partition using the
\texttt{partition} argument; the two partitions need not have the same
required sample size. The purpose of including
both power methods is to give users a fast, theory-based approximation
where appropriate and a simulation-based assessment of the complete
testing procedure when desired.

\section{Package interface}\label{sec:interface}

The three user-facing functions are \texttt{chi\_test}, which performs a test,
\texttt{chi\_power}, which computes its power, and \texttt{chi\_sample\_size},
which searches for the sample size that gives a target power. They have many
arguments, but most fall into a few groups that are shared by all three
functions and mean the same in each (Table~\ref{tab:arguments}). The help
pages document every argument; here we describe the conventions.

\begin{table}[!htbp]
\centering\small
\caption{The main arguments of \texttt{chi\_test}, \texttt{chi\_power} and
\texttt{chi\_sample\_size}, grouped by role.}
\label{tab:arguments}
\begin{tabular}{p{0.13\linewidth}p{0.36\linewidth}p{0.43\linewidth}}
\toprule
\raggedright Role & \raggedright Arguments & \raggedright Meaning\tabularnewline
\midrule
\raggedright Data & \raggedright \texttt{x}, \texttt{y}, \texttt{data} & \raggedright Observations; \texttt{y} is a second sample or the null distribution; formulas and lists of two samples are accepted\tabularnewline
\raggedright Alternative & \raggedright \texttt{rxy} and its own arguments, e.g.\ \texttt{n}, \texttt{m}, \texttt{mu} & \raggedright Generator of data under the alternative (power and sample size); its arguments are given by name, and vectors of values give power curves\tabularnewline
\raggedright Null & \raggedright \texttt{y = "pnorm"} with parameters by name; \texttt{phat}; \texttt{pnull}, \texttt{pdf}, \texttt{pmnull}, \texttt{p} & \raggedright Null distribution by name, estimated parameters, a user-supplied CDF or probability mass function, or category probabilities\tabularnewline
\raggedright Cells & \raggedright \texttt{nbins}, \texttt{bins}, \texttt{partition}, \texttt{minexpcount}, \texttt{Ranges} & \raggedright Number of cells or their boundaries, equal-space (ES) or equal-probability (EP) partition, merging of sparse cells\tabularnewline
\raggedright Statistic & \raggedright \texttt{family} & \raggedright Member of the Cressie--Read family (Pearson by default)\tabularnewline
\raggedright $p$-value & \raggedright \texttt{p\_method}, \texttt{B} & \raggedright Asymptotic, parametric bootstrap or permutation $p$-value\tabularnewline
\raggedright Power & \raggedright \texttt{method}, \texttt{alpha}, \texttt{power} & \raggedright Analytic or simulated power; level; target power for \texttt{chi\_sample\_size}\tabularnewline
\raggedright Dispatch & \raggedright \texttt{problem}, \texttt{type}, \texttt{dimension} & \raggedright Usually detected from the data; can be set explicitly\tabularnewline
\bottomrule
\end{tabular}
\end{table}

As in \texttt{stats::ks.test}, a null distribution can be given by name, with
fixed parameters passed by name and estimated parameters listed in
\texttt{phat}, for example \texttt{chi\_test(x, "pnorm", phat=c("mean","sd"))};
for the continuous distributions of \textbf{R} no quantile function is needed.
Categorical data can be tested against category probabilities \texttt{p}, as
in \texttt{chisq.test}. In \texttt{chi\_power} and \texttt{chi\_sample\_size}
the alternative is a function that generates data, and any argument whose name
matches an argument of this function is passed to it; vectors of values are
paired elementwise and give a power curve, for instance over a parameter or
over the sample size. The problem (\texttt{"gof"} or \texttt{"2sample"}), the
data type and the dimension are detected automatically, but explicit choices
are useful in reproducible analyses, especially when numeric observations
could reasonably be interpreted as either discrete or continuous. The examples
use Pearson's statistic, for which both tests and analytic power are
available; other members of the family can be used for testing and
simulated power.

Results print as compact reports in the style of
\texttt{stats::chisq.test}; \texttt{summary} adds the fitted parameters
and the final cells, \texttt{chi\_cells} returns the cells with observed
and expected counts, residuals and each cell's contribution to the
statistic, and \texttt{as\_htest} converts a result to a standard
\texttt{htest} object. Internally, the three functions dispatch to specialized
routines for each combination of problem, data type and dimension.

\subsection{An integrated testing and study-planning workflow}\label{sec:workflow}

The fitted-normal example in the Examples section also demonstrates a practical advantage of a common interface. The same null specification,
here the normal family given by name with both parameters estimated, can be supplied to a test, an analytic calculation of its rejection probability under the null, a power calculation under an alternative, and a sample-size search: 

\begin{verbatim}
fit <- chi_test(rt(400, 5), "pnorm", phat=c("mean", "sd"))
size <- chi_power(function() rnorm(400), "pnorm", phat=c("mean", "sd"))
pow <- chi_power(function() rt(400, 5), "pnorm", phat=c("mean", "sd"))
ss <- chi_sample_size(function(n) rt(n, 5), "pnorm", phat=c("mean", "sd"))
\end{verbatim}

For two-sample problems the workflow is even easier:

\begin{verbatim}
rf <- function(n, p) list(x=table(c(0:10, rbinom(n, 10, 0.5))) - 1,
                          y=table(c(0:10, rbinom(n, 10, p))) - 1)
fit <- chi_test(rf(400, 0.5))
pow <- chi_power(rf, n=400, p=c(0.5, 0.6))
ss <- chi_sample_size(rf, p=0.6)
\end{verbatim}

Table~\ref{tab:workflow} compares the inputs and intermediate operations of such a workflow with those of existing interfaces.

\begin{table}[!htbp]
\centering\small
\caption{Inputs and intermediate operations in a continuous fitted-null
GOF workflow. The comparison concerns interfaces and supported tasks,
not statistical superiority or measured user effort.}
\label{tab:workflow}
\begin{tabular}{p{0.29\linewidth}p{0.31\linewidth}p{0.31\linewidth}}
\toprule
Task & \pkg{RChiSquare} & Selected existing interfaces\\
\midrule
Fitted-null test & Raw observations, null CDF and estimator &
\texttt{stats::chisq.test} requires prepared counts and probabilities;
other GOF packages offer fitted-model tests\\
Simulation of size and power & Same test specification and a null or
alternative generator & A separate simulation loop or a package-specific
power interface may be needed\\
Sample-size planning & Search using the same generator, null model and
chosen partition & \pkg{pwr} accepts effect size and degrees of freedom;
other settings may require a separate search\\
\bottomrule
\end{tabular}
\end{table}

The benefit is not only a claim of fewer lines of code in every comparison.
It is that the partitioning, estimation, and testing conventions are
carried into simulation and study planning without requiring the user
to reconstruct cell probabilities or a separate effect-size measure.
The user must still choose and assess the partition. If empirical
Type~I error is of interest, it requires a separate simulation under
the null for the particular model, sample size, and testing procedure.

\section{Examples}\label{sec:examples}

The examples use simulated data and the results of the executed
reproducibility document accompanying this paper, which also shows the
complete printed output of every call in the listings below.  All Monte Carlo power
estimates below use $B=1000$ replications.  The significance level is
$0.05$.  The comparison tables report every method returned by the
corresponding software, while the discussion focuses on the largest
estimated power for each alternative.  These are comparisons for the
specified designs, not general rankings of testing procedures.

\subsection{Discrete one-dimensional two-sample problem:
binomial distributions}\label{sec:binomial}

Consider independent samples of sizes $n=250, m=200$ from
$\operatorname{Binomial}(10,0.5)$ and
$\operatorname{Binomial}(10,p)$.  The two-sample null hypothesis is
equality of the underlying distributions; the testing procedure does
not assume the binomial family or its generating parameters.
For the generated sample with $p=0.60$, the Pearson test returned
$X^2=31.2$ on seven degrees of freedom
($p<0.001$), rejecting equality.

\begin{verbatim}
library(RChiSquare)
set.seed(101)
x1 <- rbinom(250, 10, 0.5)
y1 <- rbinom(200, 10, 0.6)
test1 <- chi_test(x1, y1)
\end{verbatim}

For the power study the alternative probability varies from $0.50$
to $0.60$ in increments of $0.01$. The generator returns samples of sizes 250 and 200, with the two binomial probabilities supplied as arguments. The companion R Markdown completes this power calculation and the
comparison with \CRANpkg{R2sample}~\citep{pkg_R2sample,rolke2025}; the estimates below are taken from
that rendered run.

\begin{verbatim}
rbinom_pair <- function(px=0.5, py=0.55)
  list(x=rbinom(250, size=10, prob=px), y=rbinom(200, size=10, prob=py))
pgrid <- seq(0.50, 0.60, by=0.01)
power1 <- chi_power(rxy=rbinom_pair, px=0.5, py=pgrid, method="analytic",
                    seed=111, maxProcessor=1)
r2sample_power <- R2sample::twosample_power(rbinom_pair, 0.5, pgrid,
                                            seed=112, B=1000)
\end{verbatim}

\begin{figure}[!htbp]
\centering
\includegraphics[width=\linewidth]{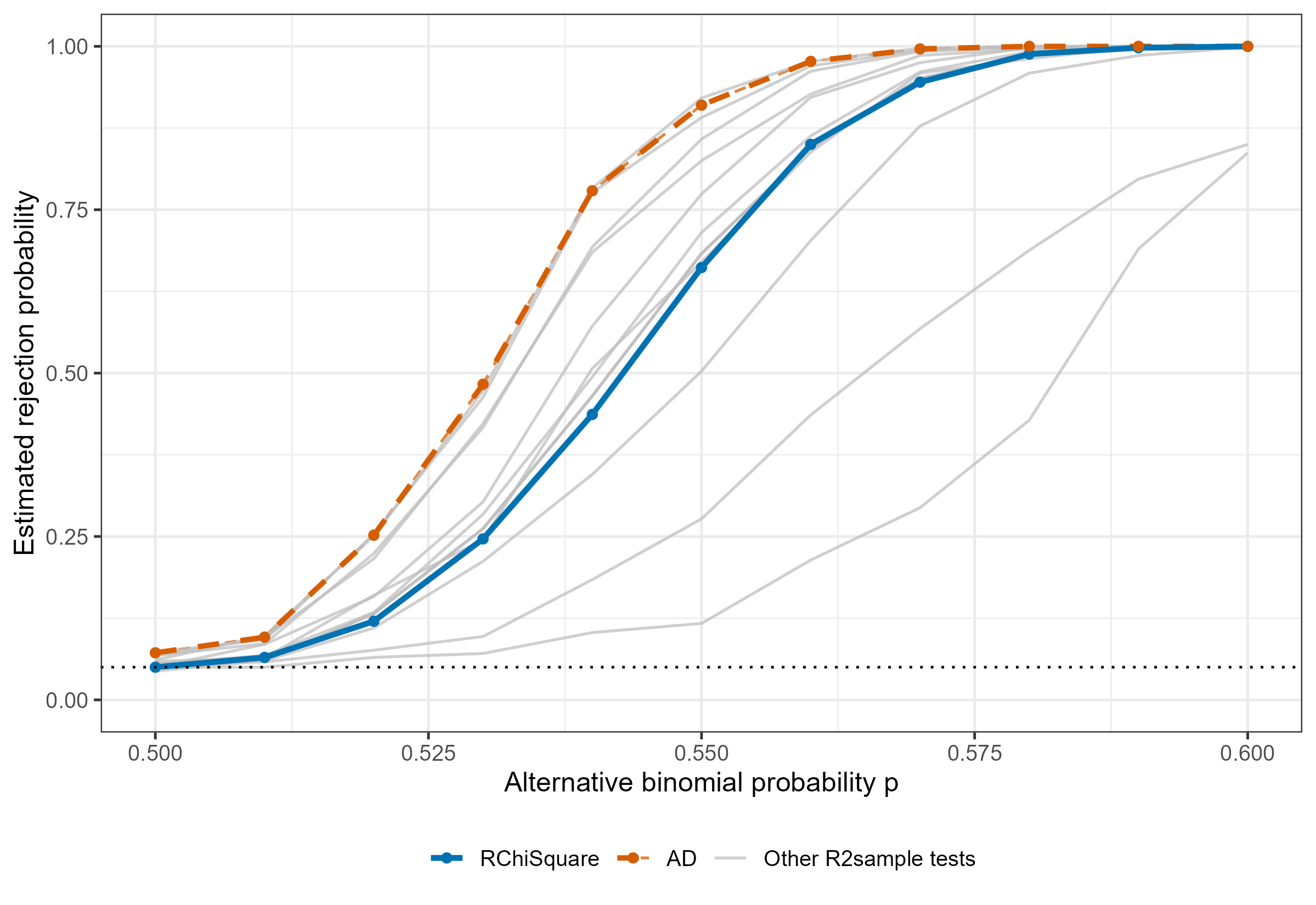}
\caption{Power curves for the discrete two-sample binomial example ($n=250$, $m=200$). The RChiSquare Pearson test is blue, the \pkg{R2sample} Anderson--Darling (AD) test (shown as a representative high-power EDF test) is orange dashed, and the other 13 \pkg{R2sample} procedures, including Wassp1, are gray. The Wassp1 estimate is slightly higher than AD at $p=0.55$ in Table~\ref{tab:binomialpower}. The RChiSquare curve uses the package's analytic scaled-noncentral-$\chi^2$ approximation; the \pkg{R2sample} curves use 1,000 Monte Carlo replications at each alternative. The dotted horizontal line denotes the nominal level $0.05$. The RChiSquare curve and its table entry refer to the same analytic result at $p=0.55$; the \pkg{R2sample} results are simulation estimates.}
\label{fig:binomialpower}
\end{figure}

The RChiSquare analytic power estimates at $p=0.50,0.51,\ldots,0.60$
were respectively $0.050$, $0.065$, $0.120$, $0.246$, $0.437$,
$0.662$, $0.850$, $0.945$, $0.988$, $0.998$, and $1.000$ (rounded).
These two-sample analytic values use alternative cell probabilities
estimated from automatically sized simulated reference data and therefore carry
some Monte Carlo error.
Figure~\ref{fig:binomialpower} shows the power curves, and Table~\ref{tab:binomialpower} compares all methods at $p=0.55$.
The largest estimated power is $0.921$ for the Wasserstein-1 (Wassp1) test in
\pkg{R2sample}, versus $0.662$ for RChiSquare. Among the chi-square-style
methods reported by \pkg{R2sample}, EP small has the highest estimate
($0.715$).

\begin{table}[!htbp]
\centering\small
\caption{Estimated power for the discrete two-sample alternative
$p=0.55$ ($n=250$, $m=200$, $B=1000$). All methods returned by
\pkg{R2sample} are included. The largest estimate is bold.}
\label{tab:binomialpower}
\begin{tabular}{lr@{\qquad}lr}
\toprule
Method & Power & Method & Power\\
\midrule
RChiSquare Pearson & 0.662 & R2sample KS & 0.825\\
R2sample Kuiper & 0.670 & R2sample CvM & 0.891\\
R2sample AD & 0.910 & R2sample ZA & 0.277\\
R2sample ZK & 0.117 & R2sample ZC & 0.503\\
R2sample Wassp1 & \textbf{0.921} & R2sample EppsS & 0.774\\
R2sample HHG & 0.858 & R2sample ES large & 0.683\\
R2sample ES small & 0.683 & R2sample EP large & 0.683\\
R2sample EP small & 0.715 & & \\
\bottomrule
\end{tabular}
\end{table}

\subsection{Continuous one-dimensional goodness-of-fit:
normal versus Student's \textit{t}}\label{sec:normal}

The composite null is $N(\mu,\sigma^2)$, with both parameters
estimated from the data.  The alternative is a Student $t$
distribution with five degrees of freedom, scaled to unit variance;
the distinction is primarily in distributional shape and tails.
With $n=400$ and the default nine requested bins (seven plus the
number of estimated parameters), the observed Pearson results
were $X^2_{\mathrm{ES}}=16.8$ (six degrees of freedom,
$p=0.00994$) and $X^2_{\mathrm{EP}}=13.2$ (six degrees of
freedom, $p=0.0393$). Both tests rejected at level $0.05$.
Parametric bootstrap $p$-values from 999 samples of the fitted normal
distributions, with the parameters re-estimated and the cells
reconstructed for every sample, are $0.008$ (ES) and $0.029$ (EP), so
both rejections hold without the chi-square approximation.
The test gives the null family by name, as in \texttt{stats::ks.test},
and lists the estimated parameters in \texttt{phat}; starting values come
from the sample moments, and the final estimates minimize the chi-square
statistic on the final cells. Because R provides the quantile function
\texttt{qnorm}, the equal-probability cells need no further input; the same
holds for the other continuous distributions of \texttt{stats}. The functions
\texttt{pnormal}, \texttt{qnormal} and \texttt{estimate\_normal} are needed
only for the comparison with \CRANpkg{Rgof}.

\begin{verbatim}
pnormal <- function(z, theta) pnorm(z, mean=theta[1], sd=theta[2])
qnormal <- function(u, theta) qnorm(u, mean=theta[1], sd=theta[2])
estimate_normal <- function(z) c(mean=mean(z), sd=sd(z))
r_t5 <- function(n=400) rt(n, 5)*sqrt(3/5)
p_t5 <- function(z) pt(z/sqrt(3/5), 5)
set.seed(201)
x2 <- r_t5(400)
test2 <- chi_test(x2, "pnorm", phat=c("mean", "sd"))
boot2 <- chi_test(x2, "pnorm", phat=c("mean", "sd"), p_method="bootstrap",
                  B=999, seed=202)
r_t5_sample <- function(n=400) r_t5(n)
power2 <- chi_power(r_t5_sample, "pnorm", phat=c("mean", "sd"), alt_cdf=p_t5,
                    nbins=c(6, 8, 10, 12), method="analytic", seed=202)
power2_analytic_grid <- chi_power(r_t5_sample, "pnorm", phat=c("mean", "sd"),
                                  nbins=c(6, 8, 10, 12), method="analytic",
                                  seed=202, maxProcessor=1)
rgof_power2 <- Rgof::gof_power(pnormal,
  rnull=function(p) rnorm(400, p[1], p[2]), ralt=r_t5, param_alt=400,
  nbins=c(10, 8), phat=estimate_normal, TSextra=list(qnull=qnormal),
  B=1000, seed=202)
\end{verbatim}

\begin{figure}[!htbp]
\centering
\includegraphics[width=\linewidth]{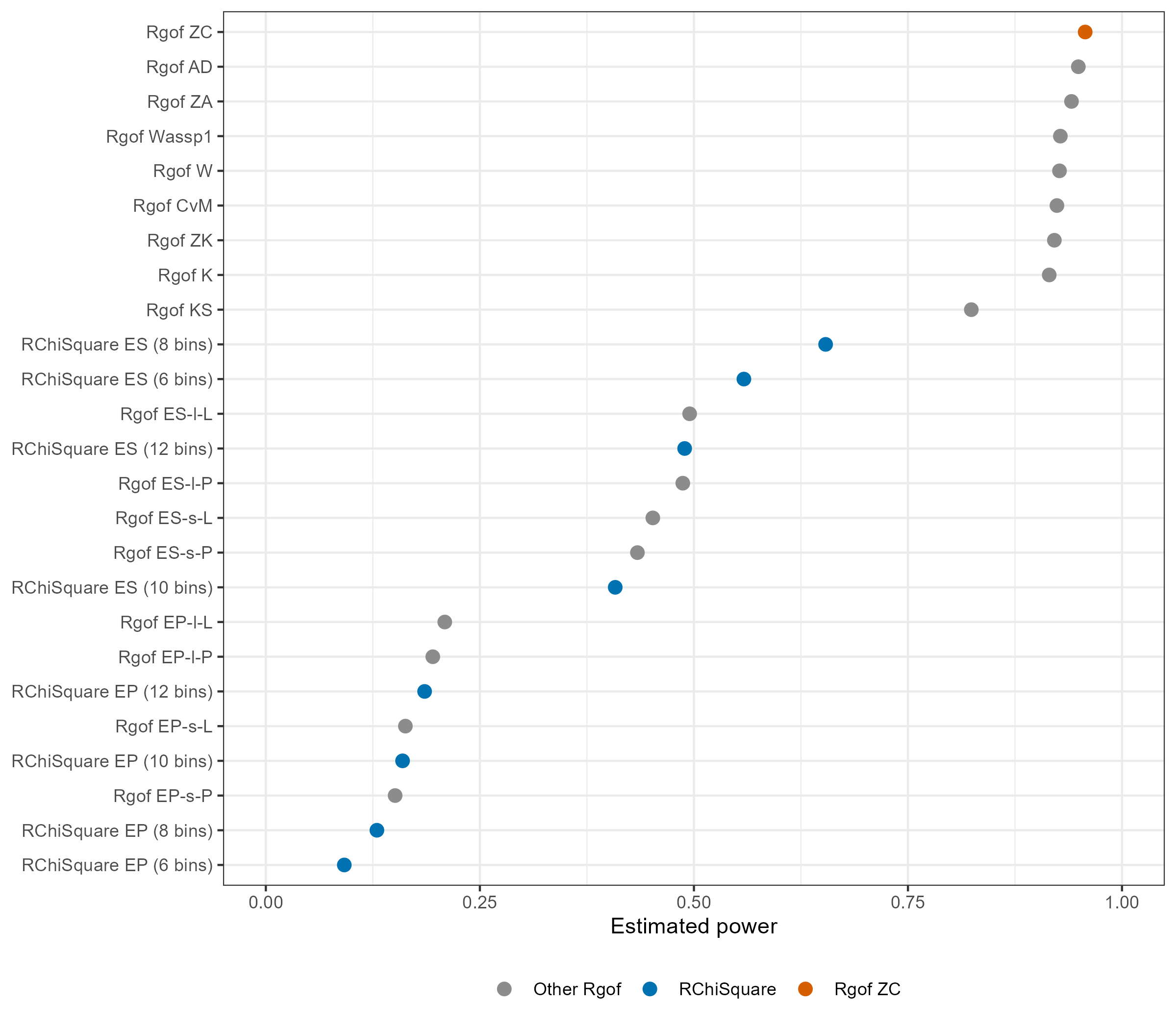}
\caption{Estimated power for goodness-of-fit against a standardized Student $t_5$ alternative ($n=400$). All 17 \pkg{Rgof} procedures and RChiSquare ES and EP at 6, 8, 10 and 12 bins are displayed. Rgof ZC (orange) has the highest value; RChiSquare methods are blue. RChiSquare values are analytic approximations from \texttt{power2\_analytic\_grid}, which estimates alternative cell probabilities using reference draws; Table~\ref{tab:normalanalytic} instead uses \texttt{power2} with an explicitly supplied alternative CDF. Rgof values use $B=1000$ Monte Carlo replications.}
\label{fig:normalpower}
\end{figure}

Table~\ref{tab:normalpower} combines analytic RChiSquare Pearson power
approximations with Monte Carlo estimates from all methods returned by
\pkg{Rgof}~\citep{pkg_Rgof,rolke2025}. The \texttt{power2\_analytic\_grid} and
\texttt{rgof\_power2} calls above provide the results plotted in
Figure~\ref{fig:normalpower}. The separate \texttt{power2} call supplies
the analytic approximations in Table~\ref{tab:normalanalytic}, using the
explicit alternative CDF \texttt{alt\_cdf=p\_t5}. In contrast, the grid
calculation omits \texttt{alt\_cdf} and uses the package's generator-based
alternative-probability calculation; both are analytic, but their input
probabilities and resulting estimates differ. The \texttt{nbins=c(10,8)}
setting in \pkg{Rgof} was chosen to match the nominal bin settings, though
matching settings does not imply identical partitions or calibration.
The largest reported value is $0.957$ for \pkg{Rgof}'s ZC test; the
largest RChiSquare analytic value in Figure~\ref{fig:normalpower} is
$0.654$ (ES, eight bins). The \pkg{Rgof} results are based on $B=1000$
Monte Carlo replications, while the RChiSquare values are not.

\begin{table}[!htbp]
\centering\small
\caption{Estimated power for standardized $t_5$ versus a fitted normal
model ($n=400$). RChiSquare Pearson entries are analytic approximations
without an explicitly supplied alternative CDF; \pkg{Rgof} entries
are Monte Carlo estimates ($B=1000$). The largest value is bold.}
\label{tab:normalpower}
\begin{tabular}{lr@{\qquad}lr}
\toprule
Method & Power & Method & Power\\
\midrule
RChiSquare ES, 6 bins & 0.558 & RChiSquare EP, 6 bins & 0.092\\
RChiSquare ES, 8 bins & 0.654 & RChiSquare EP, 8 bins & 0.130\\
RChiSquare ES, 10 bins & 0.408 & RChiSquare EP, 10 bins & 0.160\\
RChiSquare ES, 12 bins & 0.489 & RChiSquare EP, 12 bins & 0.185\\
Rgof KS & 0.824 & Rgof K & 0.915\\
Rgof AD & 0.949 & Rgof CvM & 0.924\\
Rgof W & 0.927 & Rgof ZA & 0.941\\
Rgof ZK & 0.921 & Rgof ZC & \textbf{0.957}\\
Rgof Wassp1 & 0.928 & Rgof ES-l-P & 0.487\\
Rgof ES-s-P & 0.434 & Rgof EP-l-P & 0.195\\
Rgof EP-s-P & 0.151 & Rgof ES-l-L & 0.495\\
Rgof ES-s-L & 0.452 & Rgof EP-l-L & 0.209\\
Rgof EP-s-L & 0.163 & & \\
\bottomrule
\end{tabular}
\end{table}

Table~\ref{tab:normalanalytic} uses an explicitly supplied alternative
CDF, whereas Table~\ref{tab:normalpower} estimates alternative cell
probabilities from the generator. Thus, for example, the EP ten-bin
values $0.174$ and $0.160$ are two analytic approximations with different
probability inputs, not two estimates obtained under identical inputs;
across the eight configurations the two calculations differ by at most
about $0.03$.
When the alternative CDF is known, the explicit-\texttt{alt\_cdf}
calculation is preferable because it avoids estimating these cell
probabilities from reference draws. For comparison, a naive fully
specified-null calculation using fixed $N(0,1)$ EP quantile cells,
$K-1$ degrees of freedom, and the standard Pearson noncentrality gives
power $0.603$ at ten bins, versus $0.174$ from the fitted-null scaled
approximation with the supplied alternative CDF. The naive calculation
omits the population projection onto the fitted normal family; it is not
an alternative estimate of the power of the implemented composite-null
procedure.

\begin{table}[!htbp]
\centering\small
\caption{Analytic Pearson power approximations for the standardized
$t_5$ alternative versus a fitted normal model ($n=400$).
The normal and scaled noncentral $\chi^2$ approximations are shown
for both partition types.}
\label{tab:normalanalytic}
\begin{tabular}{rcccc}
\toprule
Requested bins & ES normal & ES scaled $\chi^2$ & EP normal & EP scaled $\chi^2$\\
\midrule
6  & 0.631 & 0.573 & 0.090 & 0.100\\
8  & 0.720 & 0.688 & 0.146 & 0.141\\
10 & 0.493 & 0.431 & 0.187 & 0.174\\
12 & 0.567 & 0.514 & 0.216 & 0.199\\
\bottomrule
\end{tabular}
\end{table}

Table~\ref{tab:normalpower} also provides a sensitivity analysis for
partition construction. For ES, analytic power is $0.558$, $0.654$,
$0.408$, and $0.489$ for 6, 8, 10, and 12 requested bins, respectively;
for EP, the corresponding values are $0.092$, $0.130$, $0.160$, and
$0.185$. The non-monotone ES pattern shows that increasing the number
of bins need not improve power. These values are analytic approximations
for the specified fitted-normal model, alternative, sample size, and
partition rules; they are not Monte Carlo estimates. Monte Carlo
uncertainty applies to the separate \pkg{Rgof} results.

The same problem also illustrates sample-size planning.  With ten requested
EP bins and target power $0.8$, the analytic stage returned $n=2200$
with estimated power $0.810$ after 10 power evaluations.  The simulation
stage, with $B=1000$ replications, starts from the analytic estimate and
returned the grid-rounded sample size $n=2300$, with estimated power
$0.826$, after 2 additional evaluations.

\begin{verbatim}
ss2 <- chi_sample_size(r_t5, "pnorm", phat=c("mean", "sd"), nbins=10,
                       alt_cdf=p_t5, method="simulation", seed=203)
\end{verbatim}

The compact call above illustrates the integrated sample-size interface.
To compare programming effort for the same statistical task, the supplementary
reproducibility document provides a base-R implementation of the EP Pearson
goodness-of-fit procedure: preliminary estimation of the normal parameters,
construction of equal-probability bins, minimum-Pearson-chi-square refitting
to the grouped counts, evaluation against the appropriate chi-square reference
distribution, Monte Carlo power estimation, and numerical sample-size search.
This manual implementation uses the same standardized Student $t_5$
alternative, ten requested bins, nominal significance level, and target power
as the package calculation. It illustrates the individual functions,
optimization, simulation, and search logic handled by the integrated
RChiSquare interface. The independent base-R implementation, with $B=1000$
and target power $0.8$, returned $n=2171$ (estimated power $0.805$).
This is approximately $5.6\%$ below the package's simulation estimate
of $2300$, and within the 100-unit grid spacing of the analytic estimate
of $2200$. The package search uses a two-significant-digit grid (100-unit spacing
near $n=2300$), whereas the manual search resolves individual sample
sizes. The coarser grid contributes to the difference, but does not by itself
explain the entire discrepancy. Simulation-based power estimates also
have Monte Carlo uncertainty: for $B=1000$ and power near $0.8$,
the approximate standard error is $\sqrt{0.8(1-0.8)/1000}\approx0.013$.
Thus the difference should not be attributed solely to grid rounding.

\subsection{Choosing bins and assessing sensitivity}\label{sec:binchoice}

Partition construction is part of the specification of a chi-square
test: both the number of cells and their boundaries influence which
departures from the null distribution are detected. There is no
universally optimal number of bins. The comparisons in
Table~\ref{tab:normalpower} illustrate how estimated power can change
across a small set of plausible partitions, rather than establishing
a general ranking of ES and EP.

For continuous goodness-of-fit problems, equal-probability (EP)
bins under the null are a useful initial choice because they balance
null expected counts. Equal-space (ES) bins provide an alternative
way of representing departures from the null; they can also yield
sparse tail cells. Users should inspect the resulting expected
counts and the final partition, including any cell combining,
rather than rely only on the requested number of bins. A moderate
number of bins that meets the expected-count requirements is a
reasonable starting point, not a guarantee of high power.

For two-sample tests, both samples must be compared using the same
partition. The bin boundaries and number of cells should reflect
both sample sizes and the counts in the resulting contingency table;
very fine partitions can create sparse cells and compromise the
chi-square approximation. Guidance derived from a specific
one-sample goodness-of-fit alternative should not automatically be
transferred to two-sample problems.

In either setting, a practical sensitivity check is to compare a
small range of reasonable bin counts and, where available, ES and
EP constructions, as in the example above. When a scientifically
meaningful alternative can be specified in advance, simulation-based
power can inform this choice for that particular testing problem.
By contrast, choosing the partition that yields the smallest
$p$-value on the observed data, and then reporting that $p$-value
without accounting for the selection, can invalidate nominal
significance levels. If selection uses the observed data, the
calibration should reflect the full selection procedure.

\subsection{Continuous two-dimensional two-sample problem}
\label{sec:twod}

\begin{figure}[!htbp]
\centering
\includegraphics[width=\linewidth]{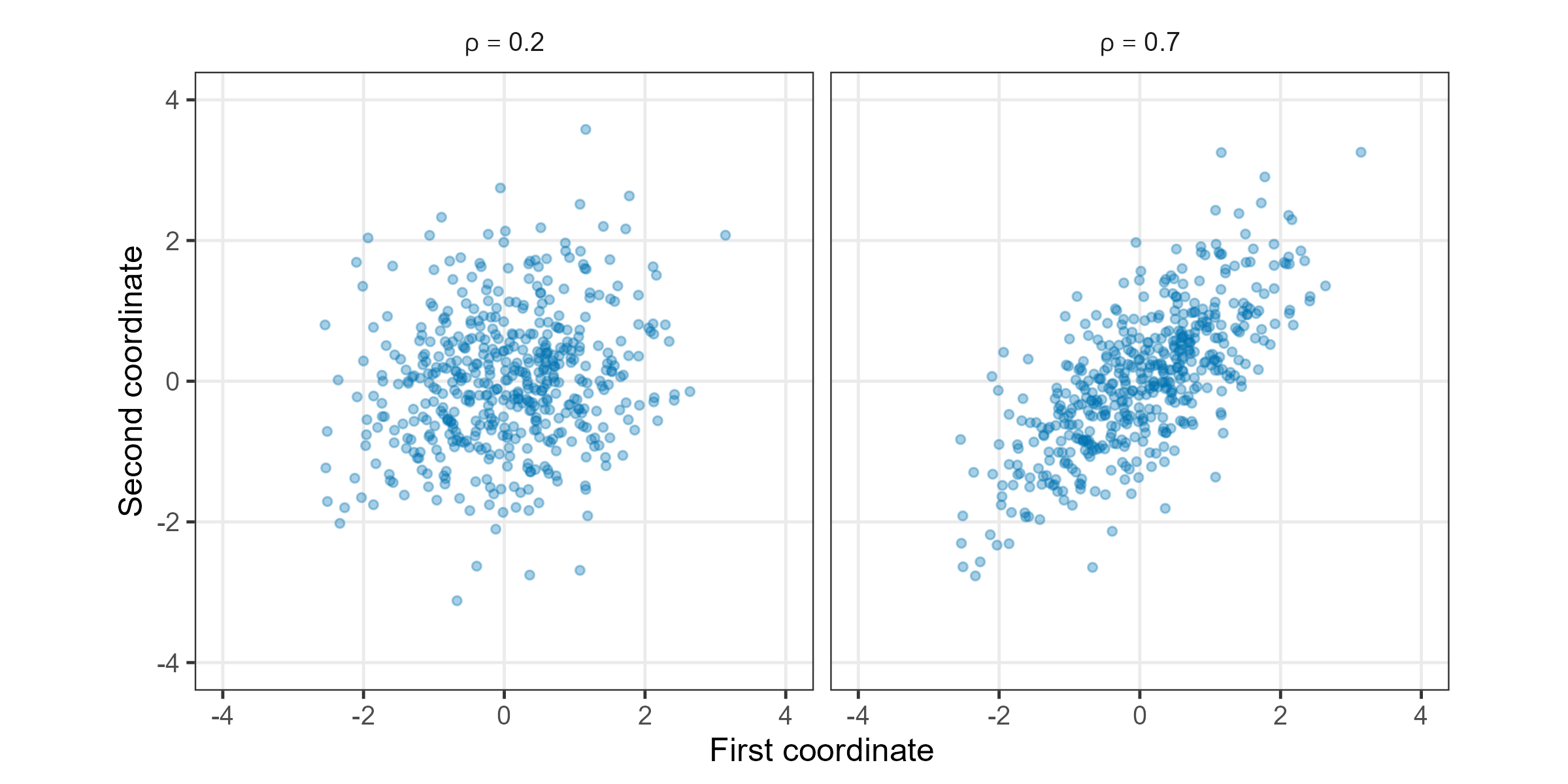}
\caption{Illustrative bivariate normal samples of size 500 with correlations $\rho=0.2$ (left) and $\rho=0.7$ (right). Both distributions have standard normal univariate marginals, while their dependence structures differ. The figure uses separately generated samples to visualize the change in correlation; the reported test statistics are calculated from the samples defined in the accompanying code.}
\label{fig:bivnorm}
\end{figure}

Two bivariate normal populations with unit-variance standard normal
marginals but correlations $0.2$ and $0.7$ are compared using
$n=m=500$ (Figure~\ref{fig:bivnorm}).  Separate marginal tests cannot systematically detect
the difference, whereas a joint partition can.

\begin{verbatim}
rbiv <- function(n, rho) mvtnorm::rmvnorm(n, sigma=matrix(c(1, rho, rho, 1), 2))
set.seed(301)
x3 <- rbiv(500, rho=0.2)
y3 <- rbiv(500, rho=0.7)
test3 <- chi_test(x3, y3, nbins=c(5, 5))
\end{verbatim}

The ES statistic was $104$ on 14 degrees of freedom;
the EP statistic was $102$ on 24 degrees of freedom.
Both tests have $p<0.001$.
Both detect the change in dependence.  This example demonstrates
two-dimensional testing without requiring a fitted parametric null.

\subsection{Continuous three-dimensional goodness-of-fit:
a three-way FGM copula}\label{sec:threed}

\begin{figure}[!htbp]
\centering
\includegraphics[width=\linewidth]{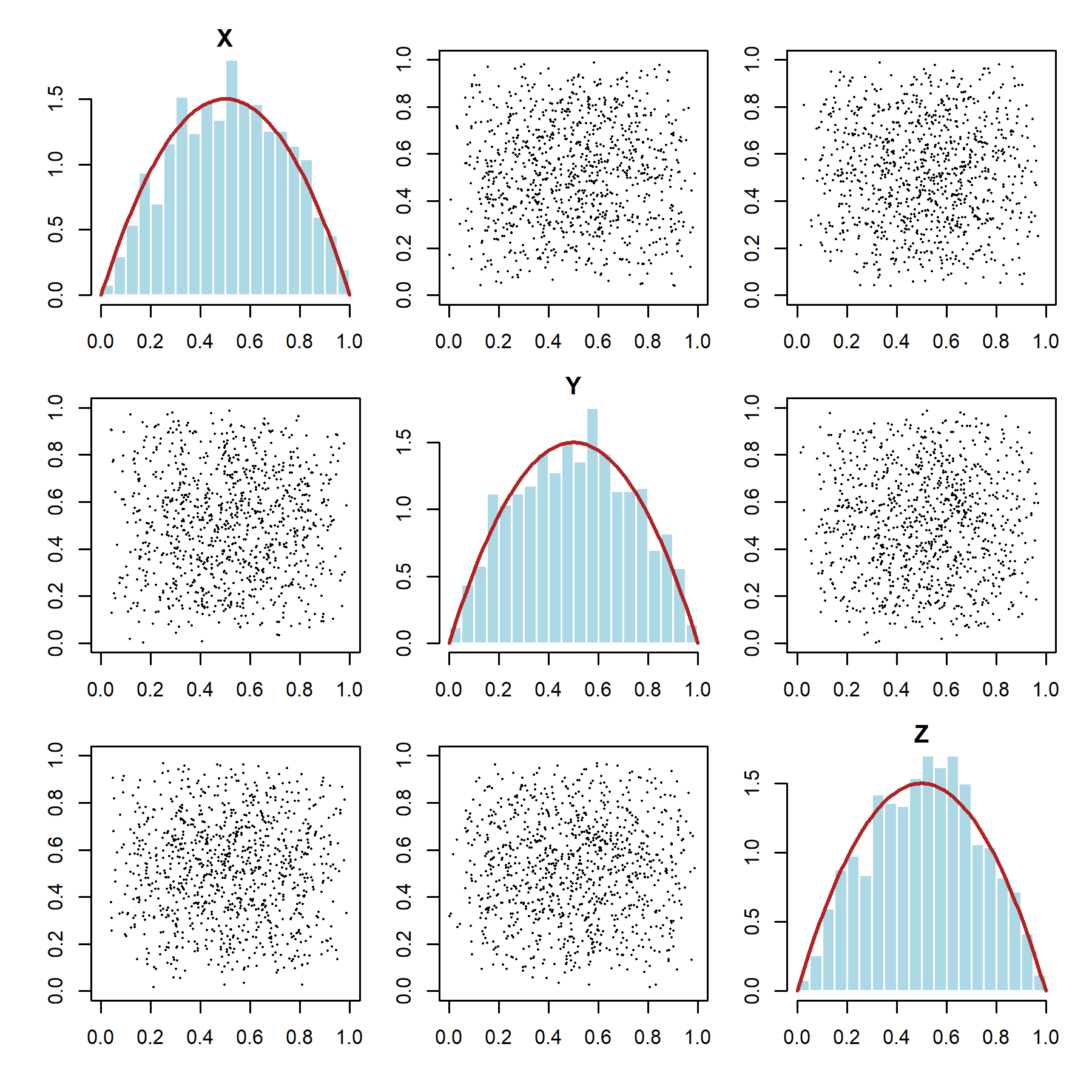}
\caption{Scatterplot matrix for 1,000 observations from the
three-dimensional Beta--FGM alternative with $\theta=1$. Diagonal
histograms show Beta$(2,2)$ marginals with their theoretical densities
superimposed; off-diagonal panels show pairwise projections. The
pairwise marginal distributions agree with the null in population,
despite the three-way dependence.}
\label{fig:fgmmarginals}
\end{figure}

Let $G$ denote the Beta$(2,2)$ CDF. Under the null, the three
coordinates are independent with joint CDF
$F_0(x_1,x_2,x_3)=\prod_{j=1}^3G(x_j)$. Under the alternative, the
three-dimensional Farlie--Gumbel--Morgenstern (FGM) construction is
\[
F_\theta(x_1,x_2,x_3)=\prod_{j=1}^3G(x_j)
\left[1+\theta\prod_{j=1}^3\{1-G(x_j)\}\right],\qquad |\theta|\leq1.
\]
All one- and two-dimensional marginals agree with the null, although
the joint distribution differs. We use $\theta=1$ and $n=1000$ to
illustrate a test sensitive to three-way dependence; Figure~\ref{fig:fgmmarginals} shows a sample from this alternative.

The null CDF, a null generator \texttt{rnull3\_beta} and an alternative
generator are defined in the companion reproducibility document. The test uses a requested five bins in each
coordinate and bounds $[0,1]^3$:
\begin{verbatim}
n4 <- 1000L
k4 <- 5L
ranges4 <- rbind(rep(0, 3), rep(1, 3))
set.seed(501)
x4 <- ralt3_beta(n4)
test4_auto <- chi_test(x4, pnull=pbeta3_null, problem="gof", type="continuous",
                       dimension="MD", nbins=k4, Ranges=ranges4,
                       minexpcount=5, family="pearson")
boot4 <- chi_test(x4, pnull=pbeta3_null, nbins=k4, Ranges=ranges4,
                  rnull=rnull3_beta, p_method="bootstrap", B=999, seed=502)
\end{verbatim}

The equal-space (ES) partition merges sparse cells from the initial
$5^3=125$ grid, leaving 97 regions. Its Pearson statistic is
$110$ on 96 degrees of freedom ($p=0.150$). The
equal-probability (EP) partition retains 125 regions and gives
$160$ on 124 degrees of freedom ($p=0.0160$). Thus EP rejects
at the $0.05$ level for this sample, whereas ES does not.
A Monte Carlo test with 999 samples from the null gives $p=0.140$ (ES)
and $p=0.026$ (EP). The EP rejection therefore holds, but its asymptotic
$p$-value is about 40\% smaller than the Monte Carlo value, as can be
expected with 125 cells and expected counts of eight.
The initial equal-space grid has 44 of its 125 cells below the
minimum expected count of five (minimum approximately 1.125), explaining
why merging leaves 97 ES regions. With an explicitly supplied common
grid, ES and EP both return $X^2=110$, 96 degrees of freedom,
and $p=0.150$: the contrast in the automatic analysis therefore
reflects different partitions, not two calculations on identical cells.
This example illustrates the sensitivity of multidimensional Pearson
tests to partition construction. The reproducibility document also evaluates the likelihood-ratio and Cressie--Read statistics. For the automatic ES partition, their statistics are 119 ($p=0.0557$) and 112 ($p=0.123$), respectively; for EP they are 164 ($p=0.0100$) and 160 ($p=0.0167$), respectively.

A separate three-dimensional discrete goodness-of-fit demonstration
in the reproducibility document uses three independent
$\operatorname{Binomial}(3,0.5)$ coordinates and $n=1000$.
Its Pearson statistic is $60.5$ on 55 degrees of freedom
($p=0.283$), with 56 retained regions.

A separate analytic calculation in the reproducibility document estimates power
at sample size 500 with three requested bins per coordinate:
\begin{verbatim}
power4 <- chi_power(ralt3_beta, par1=500, pnull=pbeta3_null, nbins=3,
                    Ranges=ranges4, method="analytic", seed=503, maxProcessor=1)
\end{verbatim}
The resulting power estimates are $0.396$ (ES) and $0.466$ (EP), from the analytic calculation with alternative cell probabilities estimated from reference draws. The analytic power calculation can be reproduced with the same alternative CDF and grid specification:
\begin{verbatim}
pbeta3_alt <- function(z) {
  if (is.matrix(z)) return(apply(z, 1L, pbeta3_alt))
  u <- pbeta(z, 2, 2)
  prod(u) * (1 + prod(1 - u))
}
power4_analytic <- chi_power(ralt3_beta, par1=500, pnull=pbeta3_null,
                             alt_cdf=pbeta3_alt, nbins=3, Ranges=ranges4,
                             method="analytic", seed=503, maxProcessor=1)
\end{verbatim}
With the alternative CDF supplied, analytic power is $0.413$ (ES) and $0.470$ (EP). Both package calculations are analytic and nearly agree; the small difference reflects estimating the alternative cell probabilities from reference draws.
Because this power calculation uses a different sample size and bin count,
these estimates are not powers for the preceding $n=1000$ test.

\subsection{Earthquake data: a three-dimensional two-sample comparison}\label{sec:quakes}

As a real-data illustration, we use the \texttt{quakes} data set
included with \textbf{R}, containing 1,000 earthquakes near Fiji.
Each observation records longitude, latitude, depth, and magnitude.
We divide the observations at the sample median magnitude and compare
the joint distributions of longitude, latitude, and depth for the two
groups. The group at or above the median contains 516 earthquakes,
and the group below the median contains 484. The formula interface
specifies the multivariate response and the grouping factor directly.

\begin{verbatim}
data("quakes", package="datasets")
quakes <- transform(quakes,
  group=factor(ifelse(mag >= median(mag), "higher", "lower")))
fit3 <- chi_test(cbind(long, lat, depth) ~ group, data=quakes,
                 family="likelihood", nbins=c(4, 4, 4))
marginal3 <- lapply(c("depth", "long", "lat"), function(v)
  chi_test(reformulate("group", v), data=quakes, nbins=7, family="likelihood"))
perm3 <- chi_test(cbind(long, lat, depth) ~ group, data=quakes,
                  family="likelihood", nbins=c(4, 4, 4),
                  p_method="permutation", B=9999, seed=1234)
\end{verbatim}

In this example we use the likelihood-ratio (log-likelihood) test
statistic for illustration, rather than the Pearson statistic.

The initial partition contains $4^3=64$ cells. After automatic
merging, the equal-space (ES) partition retains 21 regions and gives
a likelihood-ratio statistic of $112$ on 20 degrees of freedom.
The equal-probability (EP) partition retains 34 regions and gives
a likelihood-ratio statistic of $162$ on 33 degrees of freedom.
Both tests have $p<0.001$.
Because both partitions are constructed from the pooled observations and
then merged, we checked the chi-square reference distribution by permuting
the magnitude labels. Over 1,000 random reassignments of the two groups,
keeping the group sizes fixed, the asymptotic tests rejected at level $0.05$
in $5.6\%$ (ES) and $6.4\%$ (EP) of cases. With a Monte Carlo standard error
of about $0.007$, the ES test is consistent with the nominal level and the EP
test may be slightly liberal. Such a small size distortion is immaterial for
statistics this far in the tail, so the rejection does not rest on a
miscalibrated reference distribution. The package also
computes permutation $p$-values directly: with
\texttt{p\_method="permutation"} and $B=9999$ label permutations, both the
ES and the EP test have $p=0.0001$, the smallest attainable value.

One-dimensional likelihood-ratio comparisons with seven requested
bins also reject equality for depth, longitude, and latitude.
The ES statistics are $87.8$, $56.7$, and $33.2$,
respectively; the corresponding EP statistics are $83.2$,
$54.6$, and $31.4$. These comparisons do not establish
whether the joint test detects dependence differences beyond
the marginal differences. Median depth is 168.5 km in the
higher-magnitude group and 375 km in the lower-magnitude group.
Spearman's rank correlation between magnitude and depth is $-0.267$. Thus the higher-magnitude events tend to be shallower, while the lower-magnitude group contains more deep events. The number of retained regions is specific to the selected divergence family and its associated partition construction and merging; it should not be assumed identical across choices of \texttt{family}.

To identify the regions contributing most strongly to the observed
differences, \texttt{chi\_cells(fit3, "EP")} lists each region's
observed and expected counts, Pearson residuals and likelihood-ratio
contribution. The contributions sum to $112$ for the ES
partition and $162$ for the EP partition, agreeing with the
corresponding likelihood-ratio test statistics. The diagnostic tables
in the reproducibility document list the regions with the largest
likelihood-ratio contributions.

The observations may include spatially or temporally clustered
earthquake sequences, so the independence assumption underlying
the usual chi-square reference distribution warrants caution.
The example illustrates multidimensional partitioning, automatic
cell merging, and inspection of localized discrepancies rather
than establishing a causal relation between depth and magnitude.

\subsection{Interactive testing}\label{sec:shiny}

\begin{figure}[!htbp]
\centering
\includegraphics[width=0.95\linewidth]{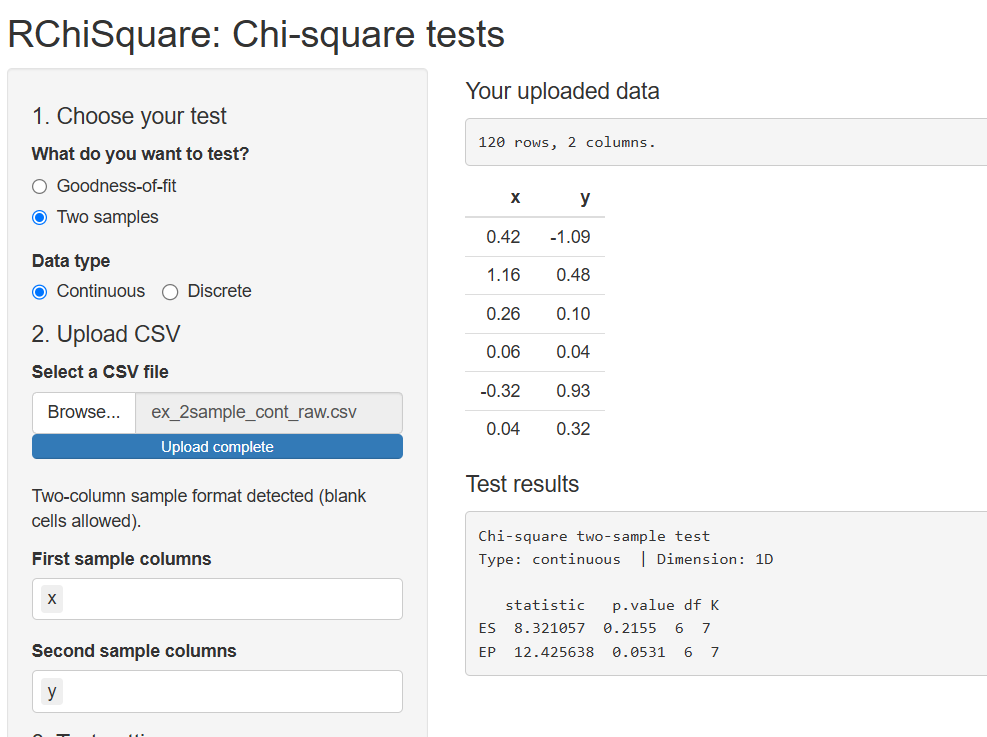}
\caption{RChiSquare Shiny interface for a continuous one-dimensional two-sample test. The user uploads a CSV file, assigns sample columns, and obtains test statistics and $p$-values for equal-space (ES) and equal-probability (EP) partitions.}
\label{fig:shiny}
\end{figure}

The package additionally provides a Shiny interface \citep{pkg_shiny},
launched with \texttt{chi\_app()}, for \emph{one-dimensional tests}. This can be useful
for applied scientists who wish to explore the
test settings and interpret the results without
writing R commands. The Shiny interface should
not be confused with the full programmatic
interface: the multidimensional examples above
are performed through \textbf{R}.
Figure~\ref{fig:shiny} shows a continuous one-dimensional two-sample analysis using uploaded CSV data.

\section{Implementation considerations and limitations}
\label{sec:implementation}

The package uses a common dispatch layer to select
the appropriate testing or power routine from
the data type, dimension, and statistical problem.
Problem-specific options are passed through the
unified functions to these routines. This design
permits the unified interface to remain relatively
simple while retaining problem-specific controls
when necessary.

Continuous multidimensional goodness-of-fit
calculations use joint CDF evaluations at
cell corners. This is convenient for many
common distributions but requires a suitable
joint CDF; a random generator alone is not
sufficient for this calculation. The number
of corners and cells increases with dimension,
so three-dimensional analyses require
attention to numerical cost.

The final partition is an important component
of the test. In particular, the usual
chi-square approximation is justified under
appropriate large-sample and expected-count
conditions. Combining sparse cells helps,
but does not remove all difficulties
associated with small samples, high
dimensions, or poorly chosen partitions.

Parameter estimation must be handled
consistently with the statistic used for
testing. In the composite-null routines,
minimum-divergence fitting on the final
partition is part of the procedure. Consequently, fitting a distribution once
and then applying a fully specified-null
chi-square power formula need not reproduce
the actual power of the fitted procedure.
Separately, re-estimating parameters to minimize the grouped statistic
can reduce sensitivity to departures compared with procedures that
retain raw-data maximum-likelihood estimates; the power implications
of estimation should therefore be considered when comparing methods
\citep{ChernoffLehmann1954,RaoRobson1974}.

The package includes a \CRANpkg{testthat} suite of 136 tests with more
than 400 expectations. Among other things they check that the statistic
agrees with \texttt{stats::chisq.test} for categorical data, that the cell
contributions sum to the statistic for every test, that a null distribution
given by name gives the same result as the equivalent user-supplied CDF,
that bootstrap $p$-values agree with a direct simulation of the statistic,
that analytic power equals the nominal level under the null hypothesis, and
that seeded calculations are reproducible and leave the user's random number
stream unchanged. Invalid inputs are checked for informative error messages.

Analytic power methods are approximations.
Their applicability varies by problem
type and divergence family; in particular,
the currently supported analytic methods
are for Pearson's statistic. For two-sample,
discrete and multidimensional problems they
average over partitions of simulated
reference data and therefore also carry
some Monte Carlo error. Simulation
offers a more direct assessment of the
complete implemented testing workflow,
at the cost of Monte Carlo error and
additional computation.

\section{Discussion}\label{sec:discussion}

The availability of many specialized chi-square
packages in \textbf{R} is valuable, but it can
leave applied users with the substantial task
of finding the appropriate functions,
understanding different input conventions,
and combining testing with study planning.
\pkg{RChiSquare} addresses this practical
problem by offering a common interface
across goodness-of-fit and two-sample
hypotheses, discrete and continuous
observations, and one-, two-, and
three-dimensional data.

The integrated workflow described earlier illustrates how a common statistical specification can be used for testing, computing analytic null rejection probabilities, power estimation, and sample-size planning. This reduces the need to translate models into separate inputs, although it does not establish that the resulting tests have exact finite-sample size.

The reported power comparisons are specific to the chosen alternatives,
sample sizes, and test settings; they do not establish uniform
superiority of any procedure, and Monte Carlo differences should be
interpreted in light of simulation error. For some alternatives considered,
other tests have substantially greater power than the chi-square procedures,
as discussed in Section~\ref{sec:whychi}.

The bin-selection guidance in the Examples section applies to both goodness-of-fit and two-sample settings, with different considerations for the two problems.

The examples illustrate two complementary
aspects of the package. The one-dimensional
examples show how testing and power analysis
can be linked in a complete workflow.
The multivariate examples demonstrate
that the same framework extends to joint
distributions, including a three-dimensional
independence alternative with unchanged bivariate marginals.
The package does not eliminate the need
for statistical judgment about the
null model, partitions, sample sizes,
or approximations. Its contribution
is to make these established methods
more accessible and coherent in practice.

\bibliographystyle{abbrvnat}
\bibliography{RChiSquareRolke}

\end{document}